%% file: main.tex
\documentclass[a4paper,11pt]{article}
\pdfoutput=1

\usepackage{jheppub}
\usepackage[T1]{fontenc}
\usepackage[utf8]{inputenc}
\usepackage{lmodern}
\usepackage{microtype}

\usepackage{bm,mathtools}
\usepackage{needspace}
\usepackage{booktabs}
\graphicspath{{figures/}}
\makeatletter
\renewcommand{\@fpheader}{}
\newcommand{\paperfigure}[4]{%
  \par\addvspace{12pt}\noindent
  \begin{minipage}{\linewidth}
    \def\@captype{figure}
    \centering
    \includegraphics[width=#1]{#2}%
    \caption{#3}\label{#4}
  \end{minipage}\par\addvspace{12pt}%
}
\makeatother

\title{\boldmath Relaxation-Driven Evolution of Gravitational-Wave Capture Kernels in Primordial Black Hole Clusters}

\author{Shenghong Li,}
\author{Yizhi Liang,}
\author{Jun Tao,}
\author{and Mian Zhu}
\affiliation{College of Physics, Sichuan University, Chengdu, 610065, China}
\emailAdd{lishenghong1@stu.scu.edu.cn}
\emailAdd{liangyizhi@stu.scu.edu.cn}
\emailAdd{taojun@scu.edu.cn}
\emailAdd{zhumian@scu.edu.cn}

\input{sections/00_abstract}

\keywords{Primordial Black Holes, Gravitational Waves, Black Holes}

\begin{document}
\hypersetup{pdftitle={Relaxation-Driven Evolution of Gravitational-Wave Capture Kernels in Primordial Black Hole Clusters},pdfauthor={Shenghong Li, Yizhi Liang, Jun Tao, Mian Zhu}}
\renewcommand{\afterProceedingsSpace}{\vspace*{16pt}}
\renewcommand{\afterTitleSpace}{\vskip 25.045pt}
\renewcommand{\afterRuleSpace}{\vskip 25.045pt}
\renewcommand{\afterAuthorSpace}{\vskip 10pt}
\renewcommand{\afterAffiliationSpace}{\vskip 7pt}
\renewcommand{\afterEmailSpace}{\vskip 28pt}
\renewcommand{\afterAbstractSpace}{\vskip 23pt}
\maketitle
\widowpenalty=10000
\clubpenalty=10000
\displaywidowpenalty=10000
\flushbottom

\input{sections/01_introduction}
\input{sections/02_framework}
\raggedbottom
\input{sections/03_background}
\clearpage
\input{sections/04_hierarchical}
\input{sections/05_discussion}

\acknowledgments
We are grateful to Jiayi Wu, Guo-He Li and Rui Yang for insightful comments on the manuscript.
This work is supported by the National Natural Science Foundation of China (12175212, 12275183, 12503005), the Sichuan Science and Technology Program (2026NSFSC0804), and the Fundamental Research Funds for the Central Universities (YJ202551).

\AddToHook{cmd/thebibliography/after}{\interlinepenalty=10000\setlength{\itemsep}{2.4pt plus 0.2ex minus 0.16ex}}
\bibliographystyle{JHEP-issues}
\bibliography{references}

\end{document}

%% file: sections/00_abstract.tex
\abstract{
In isolated clusters of primordial black holes (PBHs), two-body relaxation
reshapes the joint distribution of binary component masses.
We couple a multimass Fokker--Planck model to a Smoluchowski solver
to link mass segregation to hierarchical mergers and quantify how
relaxation drives the evolution of the gravitational-wave capture kernel.
In clusters with pronounced mass segregation, the evolving kernel
predicts substantially more captures of massive pairs than a kernel
frozen at cluster formation.
Although fewer captures of light pairs partly offset this increase in
the total count, the resulting stochastic gravitational-wave background
peaks at a higher amplitude and a lower frequency.
}

%% file: sections/01_introduction.tex
\section{Introduction}
\label{sec:intro}

\looseness=-1
Primordial black holes (PBHs) could form in the early Universe~\citep{Carr2021,CaiTongWangYan2018,LiZhuLin2026,Lewicki2023}
and could gradually assemble into dense clusters under gravity
\citep{InmanAliHaimoud2019,CarrClustering2026}. In these dense environments,
PBHs can form binaries and radiate gravitational waves (GWs) \citep{Turner1977,Bird2016}.
If the merger remnant remains bound to the cluster, it may capture
another PBH and merge again~\citep{MouriTaniguchi2002}, a form of
hierarchical merging that may be closely tied to cluster dynamics,
which is central to understanding the origin of intermediate-mass
black holes~\citep{FragioneRasio2023,NunoSiles2025,AntoniniGielesGualandris2019,SunWang2026,BarceloSastre2026}.
These mergers contribute to a stochastic
gravitational-wave background (SGWB) whose spectrum offers an
observational window into the dynamical evolution of PBH clusters
\citep{Mandic2016,ClesseGarciaBellido2017,Stasenko2025,ZhangFengAn2025LRD}.

Hierarchical mergers in PBH clusters have been studied with the
Smoluchowski coagulation equation~\citep{ZhangFengAn2025LRD},
which efficiently tracks how these mergers reshape the PBH mass spectrum.
In some models, the mass dependence of the capture kernel $K(m_1,m_2,t)$,
which specifies the capture rate per PBH pair in this equation, remains
fixed throughout the evolution~\citep{ZhangFengAn2026,Doctor2020,Blum2026}. However, as a cluster relaxes,
mass segregation substantially alters the spatial distribution of PBHs,
which becomes strongly dependent on PBH mass~\citep{Spitzer1987,AlexanderHopman2009,Delos2024,NunoSiles2025}
and directly alters the mass dependence of the capture kernel. Here, we link
mass segregation to hierarchical mergers through the capture kernel,
quantify its evolution, and assess how this evolution affects the SGWB.

In this work, we solve the orbit-averaged, multimass Fokker--Planck
(FP) equations to track mass segregation in isolated PBH
clusters~\citep{Takahashi1997,Vasiliev2017,Stasenko2022}.
The resulting spatial and velocity distributions provide the evolving
dynamical background for the Smoluchowski solver.
At each step, the solver evaluates the capture kernel $K(m_1,m_2,t)$
for the current mass pairs and updates the PBH mass spectrum to
follow successive mergers, whose redshifted GW energy spectra
collectively yield the SGWB.
Our results show that mass segregation enhances the capture kernel for massive pairs and
suppresses it for light pairs, and although these effects partly cancel
in the total count, the evolving kernel yields far more captures of
massive pairs and a stronger SGWB peak at a lower frequency than a
kernel frozen at formation.

The rest of this paper is organized as follows.
Section~\ref{sec:framework} describes the capture kernel, the evolution of
the mass spectrum and the calculation of the SGWB. In
Sec.~\ref{sec:background} we study mass segregation in isolated clusters
and its effect on the binary population and the SGWB.
Section~\ref{sec:hierarchical} examines hierarchical mergers in a dense cluster.
Section~\ref{sec:discussion} summarizes our results.

%% file: sections/02_framework.tex
\begingroup
\setlength{\abovedisplayskip}{16pt plus 3pt minus 2pt}
\setlength{\belowdisplayskip}{16pt plus 3pt minus 2pt}
\setlength{\abovedisplayshortskip}{9pt plus 3pt minus 1pt}
\setlength{\belowdisplayshortskip}{9pt plus 3pt minus 1pt}
\setlength{\parskip}{4pt plus 1pt minus 0.5pt}
\section{Gravitational-wave capture in a relaxing cluster}
\label{sec:framework}

In this section we derive the GW capture kernel for a relaxing cluster
and show how changes in encounter speeds can offset the increasing
spatial overlap of two mass components. The same kernel governs both
the growth of merger remnants and the mass distribution of SGWB sources.

For a spherical cluster, the FP model gives the PBH number density
per logarithmic mass interval as
\begin{equation}
 n_{\mathrm{bg}}(m,r,t) \equiv
 \frac{\mathrm{d}N_{\mathrm{bg}}}{\mathrm{d}^3r\,\mathrm{d}\ln m}
 = g_{\mathrm{bg}}(m,t)\,u_m(r,t),
 \label{eq:background-density}
\end{equation}
where $r$ is the distance from the cluster center and $t$ is the time
since cluster formation. The function
$g_{\mathrm{bg}}(m,t)=\mathrm{d}N_{\mathrm{bg}}/\mathrm{d}\ln m$
is the cluster-wide number spectrum without mergers and $u_m$ is the
spatial distribution of PBHs of mass $m$, with $\int u_m\,\mathrm{d}^3r=1$.
In the weak-reaction limit, captures alter $g(m,t)=\mathrm{d}N/\mathrm{d}\ln m$
without appreciably affecting the cluster potential or relaxation.
Retained remnants follow the spatial and velocity distributions of
PBHs of the same mass in the FP background.

Close PBH pairs can become bound during radiation domination as they
decouple from cosmic expansion~\citep{Sasaki2016}. In a virialized cluster,
an unbound pair can lose energy to a third PBH or to GWs. Three-body
binary formation, favored at high densities and low velocity dispersions,
declines more steeply with increasing dispersion than direct GW
capture~\citep{Franciolini2022ThreeBody}. We isolate the latter channel
to study how mass segregation affects different pairs, without assuming
that it dominates in every cluster.

A GW capture occurs when the radiated energy exceeds the initial
orbital energy of the pair. In the strong focusing limit, the quadrupole
cross section is
\begin{equation}
\begin{gathered}
 \sigma_{\mathrm{cap}}(m_1,m_2,w) = C_{12}\,w^{-18/7},\\
 C_{12} = 2\pi\left(\frac{85\pi}{6\sqrt{2}}\right)^{2/7}
 \frac{G^2(m_1+m_2)^{10/7}(m_1m_2)^{2/7}}{c^{10/7}},
\end{gathered}
 \label{eq:sigmacap}
\end{equation}
where $w=|\bm v_1-\bm v_2|$ is the relative speed before the
encounter~\citep{Peters1963,Turner1977,MouriTaniguchi2002}.
For PBHs of mass $m$, let $p_m(\bm v\mid r,t)$ denote the local velocity
probability density. Averaging $\sigma_{\mathrm{cap}}w$ gives
\begin{equation}
\begin{aligned}
 \kappa_{12}(r,t) &= \iint p_{m_1}(\bm v_1\mid r,t)\,
 p_{m_2}(\bm v_2\mid r,t)\,\sigma_{\mathrm{cap}}(m_1,m_2,w)\,w\,
 \mathrm{d}^3v_1\,\mathrm{d}^3v_2\\
 &= C_{12}\,\langle w^{-11/7}\rangle_{r,t}.
\end{aligned}
 \label{eq:kappa-local}
\end{equation}
\begingroup
\setlength{\abovedisplayskip}{9pt plus 3pt minus 3pt}
\setlength{\belowdisplayskip}{9pt plus 3pt minus 3pt}
\setlength{\abovedisplayshortskip}{5pt plus 2pt minus 2pt}
\setlength{\belowdisplayshortskip}{5pt plus 2pt minus 2pt}
For isotropic velocity distributions, we integrate over the relative
angle analytically and evaluate each of the two speed integrals using
96-point Gauss--Legendre quadrature from zero to the local escape speed.

The factor $w^{-11/7}$ favors slow encounters in the velocity average,
while the product $u_{m_1}u_{m_2}$ gives greater weight to regions
where the two mass components overlap most strongly. Integrating over
the cluster volume yields the spatial overlap $\mathcal O_{12}$ and
the capture rate per pair $K$,
\begin{equation}
\begin{aligned}
 \mathcal O_{12}(t) &= \int u_{m_1}(r,t)\,u_{m_2}(r,t)\,\mathrm{d}^3r,\\
 K(m_1,m_2,t) &= \int u_{m_1}(r,t)\,u_{m_2}(r,t)\,\kappa_{12}(r,t)\,\mathrm{d}^3r
 \equiv \mathcal O_{12}(t)\,\overline{\kappa}_{12}(t).
\end{aligned}
 \label{eq:globalK}
\end{equation}
For a randomly selected pair of PBHs with masses $m_1$ and $m_2$,
$\mathcal O_{12}(t)\,\mathrm{d}V$ gives the probability that one lies
within an infinitesimal volume $\mathrm{d}V$ centered on the other.
The local velocity distributions enter through $\overline{\kappa}_{12}$,
the spatial average of $\kappa_{12}(r,t)$ weighted by $u_{m_1}u_{m_2}$.
The logarithmic change in the capture rate per pair
$K_{12}(t)\equiv K(m_1,m_2,t)$ since cluster formation is
\begin{equation}
 \Delta\ln K_{12} = \Delta\ln\mathcal{O}_{12} + \Delta\ln\overline{\kappa}_{12},
 \label{eq:logK-decomp}
\end{equation}
where $\Delta\ln X\equiv\ln[X(t)/X(0)]$.

Even a large fractional increase in $K_{12}$ can have little effect on
the total capture rate if PBHs of either mass are rare. The number of
available pairs depends on the PBH mass spectrum, which is itself
reshaped by successive mergers.

All mass components initially follow the same isotropic Plummer
distribution. The initial PBH mass spectrum follows a power
law~\citep{Carr2017,Stasenko2022} with exponential cutoffs at low and
high masses. Over the interval \mbox{$5\,M_\odot\leq m\leq 200\,M_\odot$},
it takes the form
\begin{equation}
 g_0(m) \propto \left(\frac{m}{10\,M_\odot}\right)^{\beta}\exp\!\left[-\left(\frac{3\,M_\odot}{m}\right)^6 - \left(\frac{m}{150\,M_\odot}\right)^4\right].
 \label{eq:birthspectrum}
\end{equation}
Here $g_0(m)=g(m,0)$ is the number of PBHs per logarithmic mass interval
at formation. For $-1<\beta<0$, the number per interval decreases as
$m^\beta$ in the power-law regime, while the mass per interval increases
as $m^{\beta+1}$.

Binaries formed by GW capture are assumed to merge before the cluster
evolves appreciably~\citep{Peters1964,OLearyKocsisLoeb2009}, with the radiated mass $m_{\mathrm{rad}}$ estimated
from the nonspinning limit of a numerical relativity
fit~\citep{BarausseMorozovaRezzolla2012}.
The remnant mass and source-frame GW~energy~are
\begin{equation}
 m_{\mathrm{rem}}(m_1,m_2) = m_1 + m_2 - m_{\mathrm{rad}}, \qquad
 E_{\mathrm{GW,src}} = m_{\mathrm{rad}}c^2.
 \label{eq:radiationledger}
\end{equation}
Anisotropic GW emission imparts a recoil to the remnant, which remains
bound to the cluster with probability $p_{\mathrm{ret}}$~\citep{Gonzalez2007,AntoniniGielesGualandris2019,GerosaFishbach2021}.
Neglecting the binary's center-of-mass motion, we retain the remnant
if the recoil speed predicted by the nonspinning fit is below the local
escape speed. For each mass pair, $p_{\mathrm{ret}}$ is the fraction of
captures occurring in shells that satisfy this condition.
\par
\endgroup

Each merger replaces two PBHs with a more massive remnant that can merge
again if it remains bound and its mass lies in the window
$\mathcal S=[5,200]\,M_\odot$. The combined mass spectrum $g(m,t)$ of
the initial PBHs and these remnants obeys the Smoluchowski~equation
\begingroup
\thinmuskip=2mu\relax
\begin{equation}
\begin{aligned}
 \partial_t g(m,t) &=
 \frac{1}{2}\iint_{\mathcal S^2} g(m_1,t)\,g(m_2,t)\,K(m_1,m_2,t)\,
 p_{\mathrm{ret}}\,\delta(\ln m - \ln m_{\mathrm{rem}})\,\mathrm{d}\ln m_1\,\mathrm{d}\ln m_2\\
 &\quad - g(m,t)\int_{\mathcal S} g(m',t)\,K(m,m',t)\,\mathrm{d}\ln m'.
\end{aligned}
 \label{eq:smol-log}
\end{equation}
\endgroup
The loss term removes the two merging PBHs from their respective mass
intervals, while the delta function in the gain term places each retained
remnant at $m=m_{\mathrm{rem}}$. The factor of $1/2$ in the gain term
prevents double counting of progenitor pairs.

At each time step, the iterative scheme in Fig.~\ref{fig:mass-update}
updates the number $N_i$ and total mass $M_i$ in each logarithmic
mass bin~$i$ according to Eq.~\eqref{eq:smol-log}~\citep{TzivionReisinLevin1999}.
The solver also tracks whether retained remnants merge again.

\paperfigure{\linewidth}{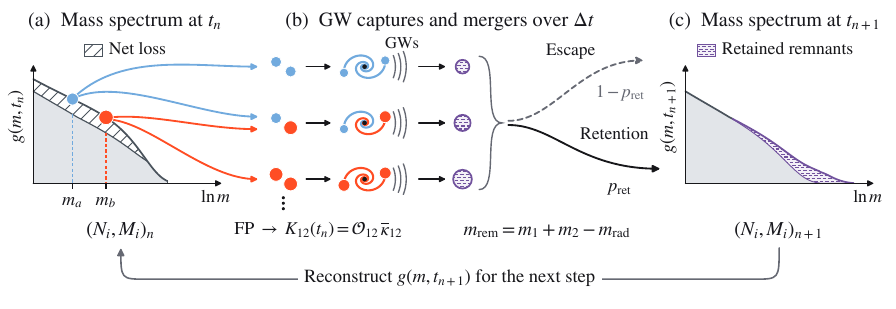}
{One time step in the evolution of the PBH mass spectrum.
The sum includes all mass pairs, three of which appear in (b).
Diagonal hatching in (a) marks the net decrease in $g(m,t)$ over the step.
Short dashes identify merger remnants in (b) and the contribution of
retained remnants in (c). The schematic omits the upper mass cut
and exaggerates the changes for clarity.}
{fig:mass-update}

The resulting PBH mass spectrum and the capture kernel together
determine the merger rate for each mass pair.
The SGWB from PBH clusters formed at redshift $z_{\mathrm{form}}$ is
obtained by summing the redshifted GW energy spectra of individual
mergers~\citep{Phinney2001}.
Since typical inspiral times after GW capture are much shorter than
the cluster relaxation time and the Hubble time, we assign each
merger the redshift of capture.

In a flat $\Lambda\mathrm{CDM}$
universe, the time--redshift relation and the cosmological frequency
shift take the form
\begin{equation}
 \frac{\mathrm{d}t}{\mathrm{d}z} = -\frac{1}{(1+z)H(z)}, \qquad f_s = (1+z)f_o,
 \label{eq:cosmology-map}
\end{equation}
where $f_s$ and $f_o$ denote
the source-frame and observed GW frequencies, respectively, and
$H(z)=H_0\sqrt{\Omega_r(1+z)^4+\Omega_m(1+z)^3+\Omega_\Lambda}$.

The present-day GW energy density per logarithmic interval in observed
frequency, in units of the critical energy density, is
\begin{equation}
\begin{aligned}
 \Omega_{\mathrm{GW}}(f_o) &=
 \frac{n_{\mathrm{cl},0}}{2\rho_{c,E}}\int \mathrm{d}t\iint
 g(m_1,t)\,g(m_2,t)\,K(m_1,m_2,t)\\
 &\quad\times\frac{E_{\mathrm{GW,src}}}{1+z(t)}
 H_e\!\bigl(\ln[(1+z)f_o]\bigr)\,\mathrm{d}\ln m_1\,\mathrm{d}\ln m_2.
\end{aligned}
 \label{eq:clusteromega}
\end{equation}
Here $\rho_{c,E}=3H_0^2c^2/(8\pi G)$ is the present critical energy
density and $(1+z)^{-1}$ accounts for the redshift of the emitted energy.
The parameter $f_{\mathrm{cl}}$, which denotes the fraction of all dark
matter in PBH clusters of mass $M_{\mathrm{cl}}$, determines their comoving
number density \mbox{$n_{\mathrm{cl},0}=f_{\mathrm{cl}}\Omega_{\mathrm{DM}}\rho_{c,E}/(M_{\mathrm{cl}}c^2)$}.
The present dark matter density parameter is $\Omega_{\mathrm{DM}}=0.265$.

For an individual merger, $H_e(\ln f_s)\,\mathrm{d}\ln f_s$
gives the fraction of the total GW energy emitted in a logarithmic
frequency interval $\mathrm{d}\ln f_s$ around $f_s$. GW capture can
produce highly eccentric binaries~\citep{OLearyKocsisLoeb2009}.
To calculate $H_e$ in the ground-based detector band,
we adopt the dominant mode of the \texttt{IMRPhenomD} waveform
for nonspinning binaries on quasi-circular orbits, as implemented
in \texttt{LALSuite}~\citep{Husa2016PhenomD,Khan2016PhenomD,LALSuite2018}.

Each merger contributes one event to the capture count, but its
weight in Eq.~\eqref{eq:clusteromega} depends on the energy it radiates
at each frequency. Two populations with the same number
of mergers can thus produce different spectra if their binaries differ in mass.
\par
\endgroup

%% file: sections/03_background.tex
\begingroup
\flushbottom
\setlength{\abovedisplayskip}{10pt plus 4pt minus 3pt}
\setlength{\belowdisplayskip}{10pt plus 4pt minus 3pt}
\setlength{\parskip}{4pt plus 1pt}
\section{Mass segregation and the gravitational-wave background}
\label{sec:background}

The SGWB peak can grow and shift to lower frequencies even when the
total capture count changes little. In this section we compare the
evolving kernel with one frozen at cluster formation and trace this
effect to the increasing contribution of massive binaries.

For an isolated Plummer cluster of $N_{\mathrm{cl}}$ PBHs, the initial
half-mass relaxation time with Coulomb logarithm $\ln\Lambda$ is~\citep{Spitzer1987}
\begin{equation}
 t_{\mathrm{rh},0} =
 \frac{0.138\,N_{\mathrm{cl}}\,r_{h,0}^{3/2}}
 {\sqrt{G M_{\mathrm{cl}}}\,\ln\Lambda},
 \qquad \ln\Lambda=\ln(0.4N_{\mathrm{cl}}).
 \label{eq:initial-relaxation-time}
\end{equation}
The relaxation age $x\equiv t/t_{\mathrm{rh},0}$ measures time since
formation in units of the initial relaxation time. At present,
$x_0\equiv T/t_{\mathrm{rh},0}$, where $T\equiv\Delta t(z_{\mathrm{form}},0)$
is the cluster age from Eq.~\eqref{eq:cosmology-map}. Among clusters
that formed at the same redshift, those with shorter relaxation
times have undergone more mass segregation.

For initially unsegregated clusters in virial equilibrium, Eddington
inversion in the common Plummer potential gives an isotropic distribution
$f_m(E,0)$ for each mass $m$, where $E$ is the specific orbital energy~\citep{Binney2008}.
The orbit-averaged FP--Poisson solver \textsc{PhaseFlow} evolves
$f_m(E,t)$ and the cluster potential $\Phi(r,t)$ self-consistently,
yielding the spatial and velocity distributions used in Eqs.~\eqref{eq:kappa-local}
and~\eqref{eq:globalK}~\citep{Vasiliev2017}.

\pagebreak
\endgroup
The cluster in Fig.~\ref{fig:kernel-mass-time} evolves for one initial
relaxation time from formation to the present ($x_0=1$). Although
the number of PBHs in each mass component remains nearly constant in
the FP background, the capture rate per pair falls to $0.32$ times its
initial value for the lightest equal-mass pairs and rises by a factor
of $58$ for the heaviest.

\begingroup
\setkeys{Gin}{trim=0 2bp 0 12bp}
\paperfigure{\linewidth}{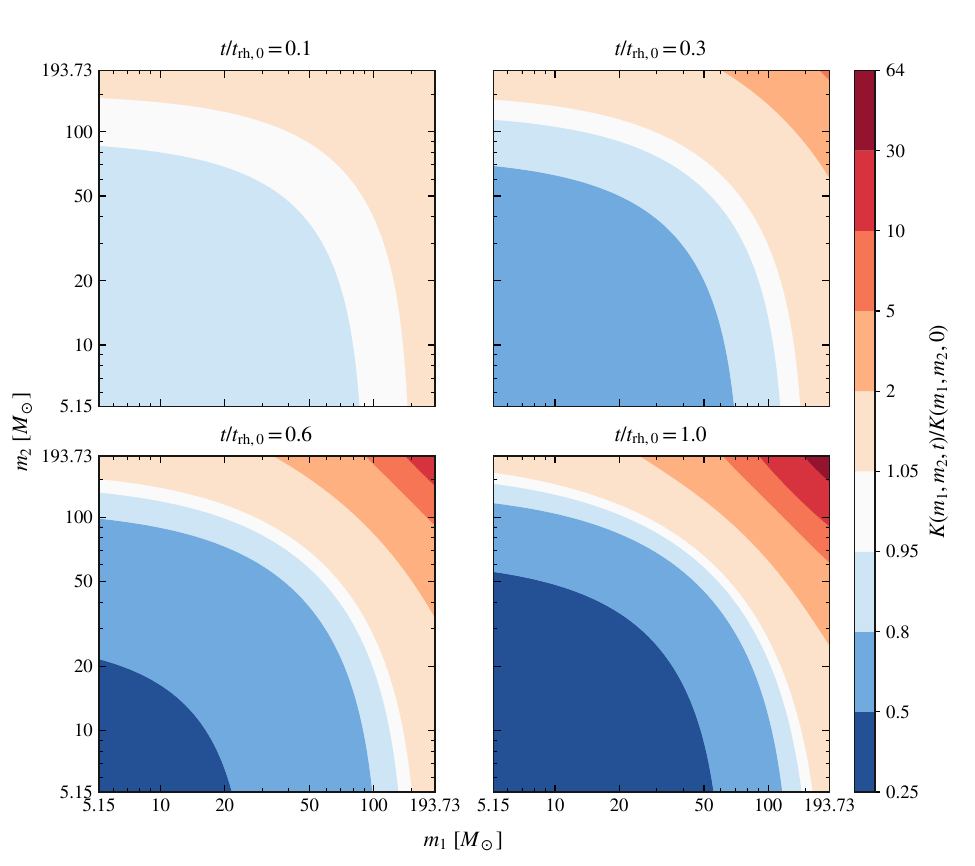}
{Evolution of $K(m_1,m_2,t)/K(m_1,m_2,0)$ in a $10^6\,M_\odot$
cluster with $r_{h,0}=149.81\,\mathrm{pc}$ and $\beta=-0.35$
in Eq.~\eqref{eq:birthspectrum}. Throughout this section, formation at
$z_{\mathrm{form}}=10$ gives $T=13.36\,\mathrm{Gyr}$ with
$H_0=67.4\,\mathrm{km\,s^{-1}\,Mpc^{-1}}$, $\Omega_m=0.312$, $\Omega_r=0$
and $\Omega_\Lambda=1-\Omega_m$. Blue and red indicate suppression and
enhancement, with white marking $0.95\leq K(t)/K(0)\leq1.05$.}
{fig:kernel-mass-time}
\endgroup

Massive PBHs sink toward the center as they transfer energy to lighter
ones~\citep{BreenHeggie2013}. The spatial weight $u_m^2$ for equal masses
in Eq.~\eqref{eq:globalK} amplifies the effect of this concentration.
Slower encounters further favor capture between massive PBHs.
For pairs of $193.73\,M_\odot$ PBHs in Fig.~\ref{fig:kernel-sgwb}(a),
the rise in the core contribution to $K_{\rm HH}$ outweighs the decline
at larger radii. The reverse holds for $K_{\rm LL}$ as
$5.15\,M_\odot$ PBHs spread outward.
At fixed PBH abundances, kernel evolution favors heavier binaries.
Their larger chirp masses enhance low-frequency
emission, while their larger total masses lower the characteristic merger
frequency. The SGWB peak in Fig.~\ref{fig:kernel-sgwb}(d) therefore
grows and shifts to lower frequencies.

\clearpage
\paperfigure{\linewidth}{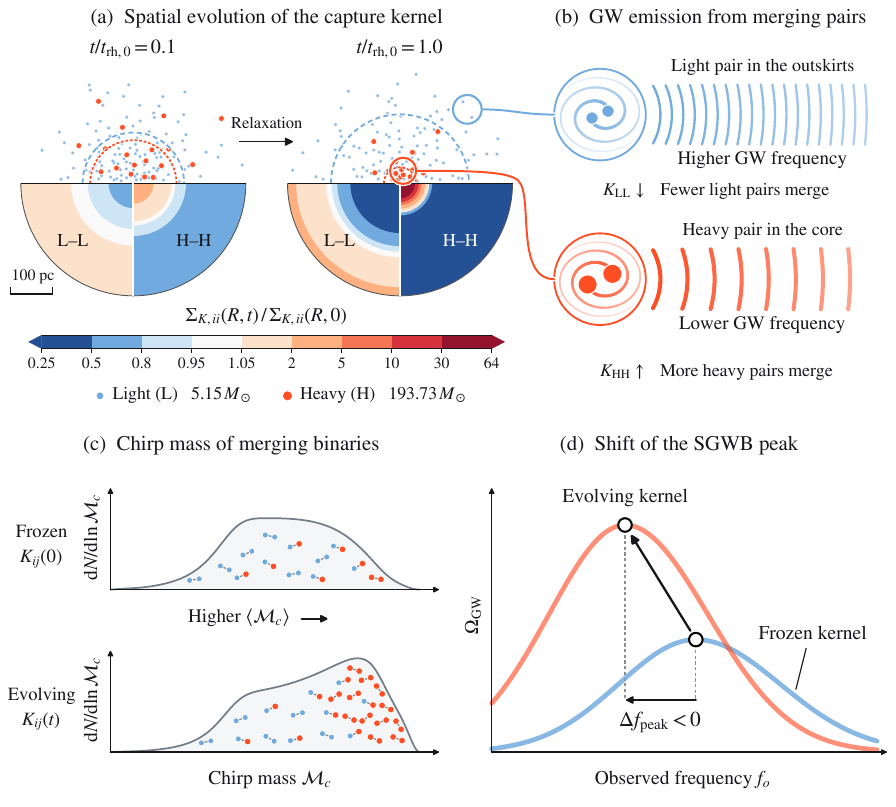}
{From mass segregation to the SGWB peak in the cluster with $x_0=1$.
(a) Dashed arcs mark the projected half-number radii. The sectors show
the line-of-sight integral $\Sigma_{K,ii}$ of $u_{m_i}^2\kappa_{ii}$
in Eq.~\eqref{eq:globalK}, divided by its initial value at the same
projected radius $R$.
(b) The wider wave spacing for the heavy pair illustrates its lower
characteristic GW frequency.
(c) $N$ counts first-generation mergers from formation to the present,
and $\mathcal M_c=(m_1m_2)^{3/5}/(m_1+m_2)^{1/5}$ is the source-frame
chirp mass. For the same PBH population history, the evolving kernel
raises $\langle\mathcal M_c\rangle$. Both smoothed distributions share the same axis scales.
The paired dots illustrate the component masses, with heavy pairs
overrepresented for clarity.
(d) Open circles mark the peaks of the schematic SGWB spectra. The
shift toward lower frequency is exaggerated.}
{fig:kernel-sgwb}

For some unequal-mass pairs, the capture kernel peaks while the spatial
overlap is still increasing. As massive PBHs sink inward, they encounter
light PBHs with a larger velocity dispersion. Slow encounters become
less frequent, reducing $\overline{\kappa}_{12}$ through the
$w^{-11/7}$ weighting in Eq.~\eqref{eq:kappa-local}.
For the pair traced by the dashed curve in Fig.~\ref{fig:kernel-turnover}(a),
the growth of $\mathcal O_{12}$ initially outweighs this decline.
As $x$ increases along the red
trajectory in Fig.~\ref{fig:kernel-turnover}(b), $\overline{\kappa}_{12}$
eventually falls faster in fractional terms than $\mathcal O_{12}$ grows.
The kernel then declines even though the spatial term in
Eq.~\eqref{eq:logK-decomp} alone would predict continued growth.

\clearpage
\paperfigure{\linewidth}{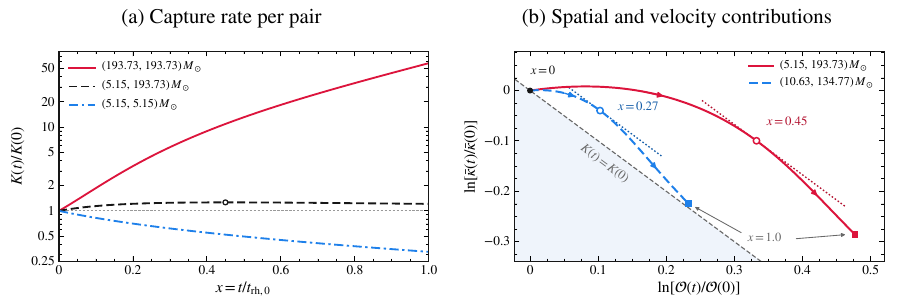}
{Evolution of the capture kernel in the cluster with $x_0=1$.
(a) Each kernel is normalized to its initial value.
(b) The trajectories show the logarithmic changes in spatial overlap
and mean rate coefficient for two unequal-mass pairs. Arrows indicate
increasing age and squares mark $x=1$. The black dashed curve in (a)
and the red trajectory in (b) describe the same mass pair.
Open circles mark the sampled maxima of $K$ for the unequal-mass pairs.}
{fig:kernel-turnover}

Even after the turnover, the kernel for this pair remains above its
initial value. The cumulative excess of captures depends both on the size
of the enhancement and on how long it persists. To isolate the effect
of kernel evolution on first-generation captures, we integrate the rate
from formation to the present for the same $g_{\mathrm{bg}}(m,t)$, using either $K(m_1,m_2,t)$ or the frozen kernel $K(m_1,m_2,0)$.

For the cluster with $x_0=1$, the frozen kernel underestimates the
total number of captures by about a fifth, yet misses nearly three
quarters of the captures in which both PBHs exceed $90\,M_\odot$.
The difference arises because the total count includes light pairs,
for which the same approximation overestimates the capture rate.
The bias toward lighter binaries persists across all three values of
the initial slope $\beta$ in Eq.~\eqref{eq:birthspectrum}.

\par\addvspace{16pt}\noindent
\begin{minipage}{\linewidth}
 \makeatletter\def\@captype{table}\makeatother
 \centering
 \linespread{1.2}\selectfont
 \caption{First-generation captures from $z=10$ to $z=0$ at the mass
 and initial radius of the cluster in Fig.~\ref{fig:kernel-mass-time}.
 In order of increasing $\beta$, $x_0=0.788$, $1.000$ and $1.261$.
 For $x_0=1$, mergers involving a remnant account for less than $2\times10^{-9}$ of all captures for either
 kernel in the full solution of Eq.~\eqref{eq:smol-log}.
 The expected counts per cluster for the evolving and frozen kernels,
 $N_{\rm dyn}$ and $N_{\rm fr}$, use the same $g_{\mathrm{bg}}(m,t)$
 at each $\beta$, with $\delta=(N_{\rm fr}-N_{\rm dyn})/N_{\rm dyn}$.
 For pairs with both masses above $90\,M_\odot$, $\delta_H$ is the
 analogous difference and $f_H=N_H/N$ for each kernel.
 The last column gives the fractional change in mean source-frame chirp mass,
 $\Delta\langle\mathcal M_c\rangle=\langle\mathcal M_c\rangle_{\rm dyn}/
 \langle\mathcal M_c\rangle_{\rm fr}-1$.}
 \label{tab:same-population-frozen}
 \small
 \setlength{\tabcolsep}{10pt}
 \par\vspace{14pt}
 \renewcommand{\arraystretch}{1.42}
 \begin{tabular}{rrrrrr}
 \toprule
 $\beta$ & $\delta\,[\%]$ & $f_{H,\rm dyn}\,[\%]$ & $f_{H,\rm fr}\,[\%]$ & $\delta_H\,[\%]$ & $\Delta\langle\mathcal{M}_c\rangle\,[\%]$ \\
 \midrule
 $-0.65$ & $-18.6$ & $12.6$ & $2.90$ & $-81.3$ & $+44.1$ \\
 $-0.35$ & $-18.8$ & $18.2$ & $5.75$ & $-74.3$ & $+37.9$ \\
 $-0.05$ & $-19.3$ & $24.8$ & $10.1$ & $-67.1$ & $+31.5$ \\
 \bottomrule
 \end{tabular}
\end{minipage}\par\addvspace{10pt}

\clearpage
\begingroup
\setlength{\parskip}{4pt}
At fixed cluster mass and initial half-mass radius, flattening the
initial mass spectrum increases the fraction of captures involving
two massive PBHs in Table~\ref{tab:same-population-frozen}. The bias in
the total count changes little across the three slopes, even though
the relative deficit of massive pairs is greatest for the steepest spectrum.

The heaviest pairs experience the largest fractional increase in $K$,
but the cutoff in Eq.~\eqref{eq:birthspectrum} makes them rare.
The largest excess of captures per cell in Fig.~\ref{fig:frozen-capture-map}
therefore occurs at somewhat lower masses, where PBHs are more
abundant and still strongly segregated. The excess extends beyond
the dashed box to pairs with only one massive component.

\setkeys{Gin}{trim=4bp 0 2bp 0}
\paperfigure{\linewidth}{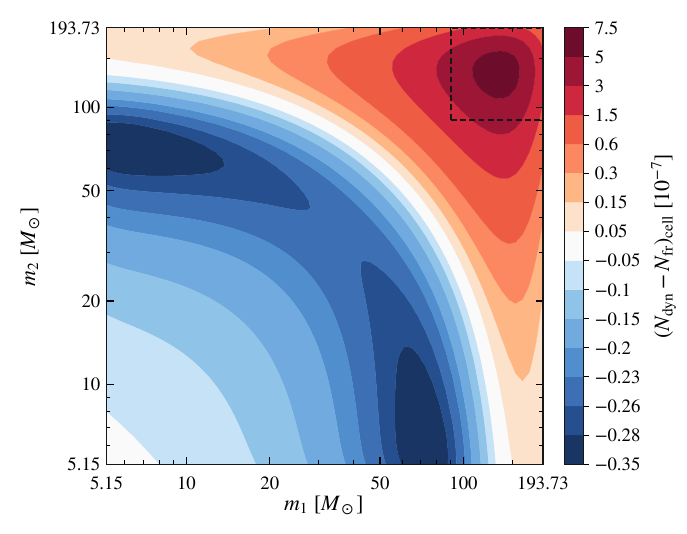}
{Cumulative difference $N_{\rm dyn}-N_{\rm fr}$ in first-generation
captures per mass cell from formation to the present for $x_0=1$.
Positive values indicate more captures with the evolving kernel.
Each off-diagonal pair is split equally between the two cells related
by $m_1\leftrightarrow m_2$. Both masses exceed $90\,M_\odot$ in the dashed box.}
{fig:frozen-capture-map}

\looseness=-1
The frozen kernel overestimates captures of light pairs, partly
offsetting the deficit for massive pairs in the total count.
Both errors, however, bias the predicted distribution toward lower
chirp masses. With the evolving kernel, the shift toward heavier
binaries in Fig.~\ref{fig:kernel-sgwb}(c) gives greater weight to
sources that radiate more energy at low frequencies. The SGWB peak
can therefore grow substantially even when the total count changes
modestly.
\par
\endgroup

\clearpage
The earlier massive PBHs concentrate in the core, the longer their
enhanced capture rate contributes to the SGWB. Holding $g(m,t)=g_0(m)$ fixed
for both kernels in Eq.~\eqref{eq:clusteromega} isolates the effect of
kernel evolution on the first-generation SGWB.

At fixed initial mass spectrum and formation redshift, the relaxation
time scales as $t_{\mathrm{rh},0}\propto M_{\mathrm{cl}}^{1/2}r_{h,0}^{3/2}/
\ln(0.4N_{\mathrm{cl}})$. This scaling allows a single
\textsc{PhaseFlow} solution to describe the family of Plummer clusters
in Fig.~\ref{fig:sgwb-peak-map}. Since the cluster abundance and the
normalization of the kernel cancel in the ratio of the two peak
amplitudes, this ratio depends on $x_0$ alone within this family.

\begingroup
\setkeys{Gin}{trim=0 13bp 0 7bp}
\paperfigure{0.97\linewidth}{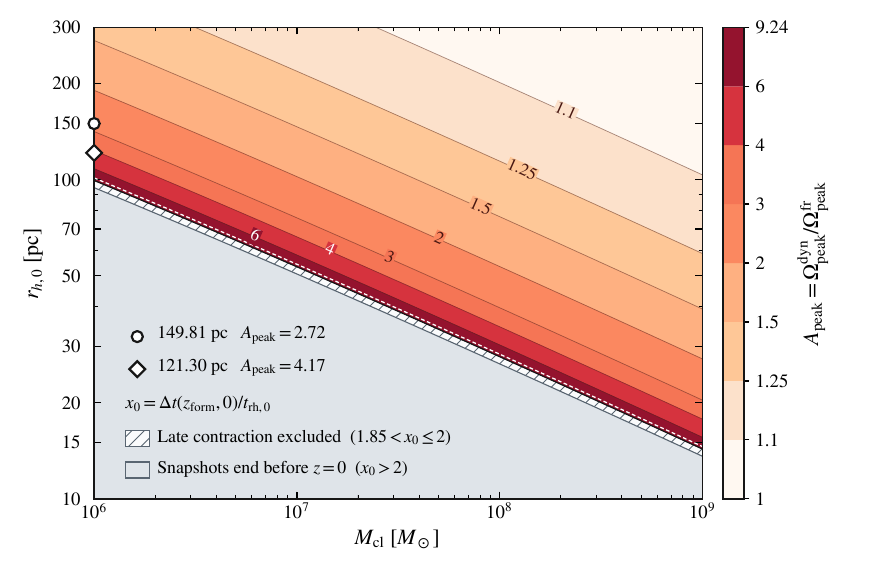}
{SGWB peak amplitude ratio $A_{\mathrm{peak}}$ (evolving to frozen)
for the initial spectrum in Fig.~\ref{fig:kernel-mass-time}.
The dashed line marks $x_0=1.80$. In the hatched region ($1.85<x_0\leq2$),
rapid core contraction makes cumulative counts sensitive to snapshot
spacing. In the gray region ($x_0>2$), the snapshots end
before the present. With 72 FP components, both marked $10^6\,M_\odot$
clusters reach the present at $x_0<1.70$. Restricting pairs to the
calibrated mass-ratio range of \texttt{IMRPhenomD}~\citep{Khan2016PhenomD}
has little effect on either peak ratio. The 64-component run ends
at $x=1$ and gives a similar ratio for the cluster marked by the circle
($x_0=1$). For this cluster, mergers involving a remnant contribute
less than $6\times10^{-9}$ of the SGWB peak amplitude for either kernel
in the full solution of Eq.~\eqref{eq:smol-log}.}
{fig:sgwb-peak-map}
\endgroup

Increasing the initial radius at fixed mass or the mass at fixed
radius lengthens the relaxation time. In the upper right of
Fig.~\ref{fig:sgwb-peak-map}, where $x_0\ll1$, mass segregation has
barely begun and the two kernels predict nearly the same SGWB peak.

The clusters marked by the circle and diamond have the same mass
and formation redshift. In the more compact of the two, marked by
the diamond, massive PBHs concentrate in the core earlier. They enhance
the low-frequency emission over a longer interval, which accounts for
the larger peak ratio.

\clearpage
Detecting the background and distinguishing the two kernels require
different comparisons. For the less compact cluster, the
\href{https://dcc.ligo.org/LIGO-G2502630/public}{O1--O4a cross-correlation spectra}
from LIGO--Virgo--KAGRA~\citep{LVK2025O4aSGWB} imply that the expected
signal-to-noise ratio (SNR) of the difference between the two spectra would remain well below unity even if
such clusters accounted for a large fraction of the dark matter.

\paperfigure{0.90\linewidth}{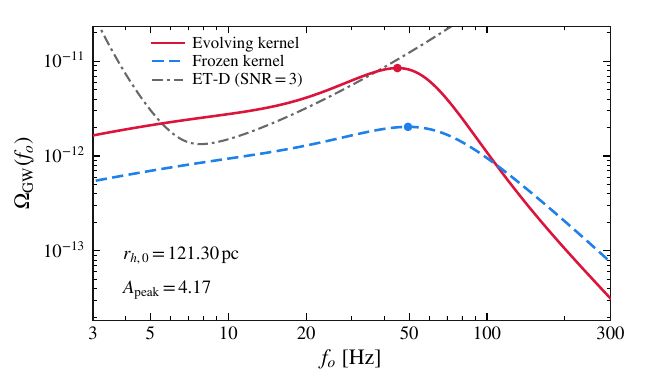}
{Present-day SGWB from first-generation captures in the cluster marked
by the diamond in Fig.~\ref{fig:sgwb-peak-map}. Dots mark the peaks for
an illustrative dark matter fraction $f_{\mathrm{cl}}=0.015$ in these
clusters. Microlensing and the imprint of PBH accretion on the cosmic
microwave background constrain the total PBH fraction
$f_{\rm PBH}\geq f_{\rm cl}$ over $5$--$200\,M_\odot$, with bounds that
depend on the mass spectrum and accretion model~\citep{Carr2021,Carr2017}.
The gray curve gives the idealized one-year power-law-integrated
sensitivity of the Einstein Telescope (ET) at $\mathrm{SNR}=3$,
assuming independent noise with the
\href{https://apps.et-gw.eu/tds/?r=14065}{ET-D design spectrum}
and an overlap reduction function of magnitude $3/8$ for all three detector
pairs over $2$--$500\,\mathrm{Hz}$~\citep{Hild2011,ThraneRomano2013}.}
{fig:sgwb-compact}

In the compact cluster, the larger contribution of massive binaries
raises the SGWB peak in Fig.~\ref{fig:sgwb-compact} and shifts it to lower
frequencies. Above the crossing, the evolving kernel gives a weaker
signal because fewer light pairs merge. The same reversal occurs in
the less compact cluster. Since $f_{\rm cl}$ multiplies both spectra
in Eq.~\eqref{eq:clusteromega}, it changes their amplitudes without
moving the peaks or the crossing frequency.

At the abundance adopted in Fig.~\ref{fig:sgwb-compact}, the one-year
ET SNR for the more compact cluster lies above the detection threshold
with the evolving kernel and below it with the frozen kernel. This
comparison uses the total spectrum before subtraction of individually
resolvable sources.

Much of the difference between the spectra has the same frequency
dependence as the compact-binary foreground. At fixed $f_{\rm cl}$,
fitting the amplitude of an $f_o^{2/3}$ foreground reduces the SNR of
$\Omega_{\rm GW}^{\rm dyn}-\Omega_{\rm GW}^{\rm fr}$ from $3.89$ to
$0.50$. Even a detectable background can thus leave the two kernels
difficult to distinguish.

%% file: sections/04_hierarchical.tex
\section{Hierarchical mergers in a dense PBH cluster}
\label{sec:hierarchical}

In this section we turn to a denser cluster, where retained remnants
encounter more potential companions as the core contracts.
Because mass segregation favors both the formation and the recapture
of massive remnants, even a kernel that reproduces the total capture
rate can underestimate the number of hierarchical mergers.

The mass spectrum evolves on a prescribed FP background in this cluster,
which does not enter the SGWB calculation in Sec.~\ref{sec:background}.
Alongside the evolving and frozen kernels, we use a rate-matched kernel
that rescales $K(m_1,m_2,0)$ at each epoch to reproduce the evolving
kernel's total capture rate on the undepleted initial population.

The same nonspinning fits determine mass loss and recoil for all
generations. Remnants above the FP grid share the spatial and velocity
distributions of its heaviest component, while their actual masses
enter the capture cross section.

\paperfigure{0.85\linewidth}{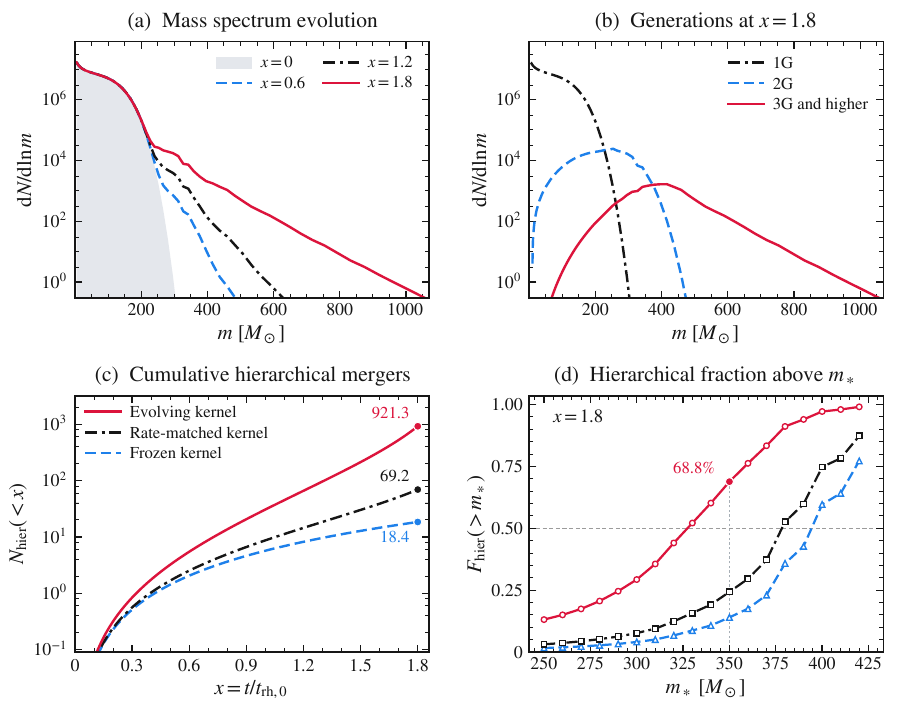}
{Hierarchical mergers in a $10^9\,M_\odot$ Plummer cluster with
$\beta=-0.35$ and $r_{h,0}=0.1\,\mathrm{pc}$, where $x=1.8$ corresponds
to $7.58\,\mathrm{Myr}$. The heaviest FP component has mass $308\,M_\odot$ and
Eq.~\eqref{eq:birthspectrum} extends to $320\,M_\odot$, above which
the expected initial count is $4.7\times10^{-5}$. The mass window
in Eq.~\eqref{eq:smol-log} is $\mathcal S=[5,3200]\,M_\odot$.
(a,b) Mass spectra for the evolving kernel, with the initial spectrum
shaded in (a) and generations separated at $x=1.8$ in (b),
where 2G denotes remnants of two initial PBHs (1G).
(c) $N_{\rm hier}(<x)$ is the mean number of mergers involving a remnant
per cluster by age $x$. (d) $F_{\rm hier}(>m_\ast)$ is their fraction
among mergers producing $m_{\rm rem}>m_\ast$ by $x=1.8$.
A cluster of the same mass and slope with $r_{h,0}=17.78\,\mathrm{pc}$
retains many 2G remnants, yet with recapture confined to $\mathcal S$
of Sec.~\ref{sec:framework}, hierarchical mergers account for less than
$4.1\times10^{-5}$ of all mergers in one initial relaxation time
($10\,\mathrm{Gyr}$) for both the evolving and frozen kernels.}
{fig:hierarchical}

\Needspace{4\baselineskip}
By $x=1.8$, the evolving and rate-matched kernels predict nearly
the same total number of mergers, yet the evolving kernel yields
$13.3$ times as many hierarchical mergers in Fig.~\ref{fig:hierarchical}(c).
The rate-matched kernel preserves the initial relative weights of
different mass pairs. As the core contracts, however, mass segregation
increases the spatial overlap of massive PBHs and favors captures
between them. The resulting second-generation remnants tend to be more
massive. The evolving kernel produces slightly fewer of them overall
than the rate-matched kernel, but the fraction born above $250\,M_\odot$
is more than ten times as large.

The higher birth masses also make a second capture more likely.
From the loss term in Eq.~\eqref{eq:smol-log}, the capture rate per
remnant of mass $m$ is
\begin{equation}
 \Gamma(m,t)=\int_{\mathcal S}g(m',t)\,K(m,m',t)\,\mathrm{d}\ln m'.
 \label{eq:remnant-capture-rate}
\end{equation}
At fixed companion mass and relative speed, the capture cross section
in Eq.~\eqref{eq:sigmacap} increases with $m$ for both kernels. The
evolving kernel also accounts for the changing spatial overlap and
relative velocities of each mass pair. Under our orbital prescription,
heavy remnants share the growing central concentration of massive
PBHs and thus encounter more potential companions. To separate kernel
evolution from changes in the mass spectrum, we evaluate $\Gamma$ with
$g=g_0$ for both kernels. The total capture rates then agree by
construction, yet at $x=1.8$ the capture rate for a $194\,M_\odot$
object is $8.6$ times as large with the evolving kernel.

The growth of the high-mass tail in Fig.~\ref{fig:hierarchical}(a,b)
reflects both the production and the recapture of massive remnants.
Producing $m_{\rm rem}>m_\ast$ requires at least one component heavier
than $m_\ast/2$, even before accounting for GW losses. As $m_\ast$
increases, this requirement selects increasingly rare PBHs from the
exponential tail of the initial spectrum. A remnant can reach the
same mass through an earlier merger of two lighter PBHs.
This difference explains why the hierarchical fraction in
Fig.~\ref{fig:hierarchical}(d) rises rapidly with the remnant mass
threshold even though hierarchical mergers account for about $4\%$
of all mergers.

The assumed remnant orbits matter most where first-generation and
hierarchical mergers contribute comparably. If all remnants heavier
than $194\,M_\odot$ follow the spatial and velocity distributions of
that mass component, the two contributions above $350\,M_\odot$ become
nearly equal. Pairs of initial PBHs massive enough to produce a remnant
above $400\,M_\odot$ are rare. Under either orbital prescription,
hierarchical mergers account for more than $90\%$ of mergers above
this threshold.

%% file: sections/05_discussion.tex
\section{Summary and discussion}
\label{sec:discussion}

In isolated PBH clusters, mass segregation enhances the capture kernel
for massive pairs and suppresses it for light pairs. A uniform density
rescaling cannot reproduce these opposing trends. For some unequal-mass
pairs, the kernel peaks and then declines despite increasing spatial
overlap. The changes for light and massive pairs partly cancel in the
first-generation capture count but both favor heavier binaries at late
times, consistent with direct $N$-body simulations~\citep{Delos2024,BarceloSastre2026}.
Relative to the frozen kernel, the evolving kernel shifts the SGWB
peak to lower frequencies and raises its amplitude by factors of
$2.72$ and $4.17$ for $r_{h,0}=149.81\,\mathrm{pc}$ and $121.30\,\mathrm{pc}$, respectively.

Hierarchical mergers produce most of the high-mass remnants in
the dense cluster of Sec.~\ref{sec:hierarchical}. As the core
contracts, $64.5\%$ of all hierarchical mergers occur in the last
ninth of the simulated interval ($1.6<x\leq1.8$).
The accumulation of remnants may in turn affect core relaxation.
At $x=1.8$, the local second mass moment $\sum_i n_i m_i^2$ in the
innermost shell, where $n_i$ is the number density in bin $i$,
exceeds its value in the merger-free FP background by $22.9\%$
when only initial PBHs can merge and by $26.8\%$ when retained
remnants can also merge. Whether mergers accelerate core collapse
remains open because the FP equations omit this feedback.

If rapidly spinning PBHs host axion clouds, radiation from tidally
induced transitions could contribute to the SGWB~\citep{Liang2026Axion}.
Even for the nonspinning binaries considered here, residual eccentricity can redistribute GW energy among
harmonics~\citep{Peters1963}.
The framework developed here may offer one way to isolate this
effect on the SGWB by varying the single-merger spectrum $H_e$ in
Eq.~\eqref{eq:clusteromega} while holding the capture history for
each kernel fixed.
Replacing the quasi-circular spectrum with one averaged over the
eccentricity distribution at fixed component masses and redshift
would quantify how residual eccentricity modifies the SGWB spectrum,
particularly in the millihertz to decihertz band.